\documentclass[conference]{IEEEtran}
\IEEEoverridecommandlockouts
\usepackage{cite}
\usepackage{amsmath,amssymb}
\usepackage{graphicx}
\usepackage{booktabs}
\usepackage{array}
\usepackage[hyphens]{url}
\usepackage{algorithm}
\usepackage{algpseudocode}

\newcommand{\cmark}{\checkmark}

\begin{document}

\title{Isolation-Aware Migration from Legacy Relational Databases to Distributed SQL: Measuring and Containing Transaction Retry Risk in AI-Assisted Modernization}

\author{\IEEEauthorblockN{Sharath Chandra Kampili}
\IEEEauthorblockA{\textit{Independent Researcher, Distributed Data Systems and Applied AI}\\
Dallas, Texas, USA\\
sharathchandra.kampili@ieee.org}}

\maketitle

\begingroup
\renewcommand\thefootnote{}
\footnotetext{\copyright~2026 IEEE. Personal use of this material is permitted. Permission from IEEE must be obtained for all other uses, in any current or future media, including reprinting/republishing this material for advertising or promotional purposes, creating new collective works, for resale or redistribution to servers or lists, or reuse of any copyrighted component of this work in other works. This is the author's accepted manuscript of a paper accepted for publication in the 2026 Germany India Conference on Innovation, Technology and Engineering (GICITE), IEEE.}
\addtocounter{footnote}{-1}
\endgroup

\begin{abstract}
Large language models (LLMs) are increasingly used to translate schemas and procedural code when enterprises migrate from single-node relational databases to distributed SQL systems. Translation, however, addresses only syntax. When the target uses optimistic, serializable concurrency control, applications written for lock-based read-committed isolation encounter serialization aborts that the original code never handled, and these failures surface under production contention rather than in functional testing. We treat this behavioral gap as a first-class migration concern. We propose eight architecture patterns that wrap probabilistic LLM translation in deterministic verification, and we integrate them into a reference architecture whose cutover is governed by service level objectives. We then evaluate the behavioral core empirically. On a single-hot-row read-modify-write microbenchmark at 32 concurrent clients, two serializable configurations abort 79--86\% of transaction attempts. A read-committed configuration aborts none, but for this code it permits lost updates. Welch tests show that the gap between serializable and read-committed isolation is significant from four clients upward. The two serializable engines differ by a smaller, though significant, 6--9 percentage points. Aborts vanish when clients stop sharing rows. A bounded retry envelope converts almost all aborts into commits, at a 5.5-fold throughput cost relative to read committed. On a mixed workload, unmodified code exposes application-visible failures in 11--28\% of transactions. Wrapping scanner-flagged transactions in the envelope removes 99.3\% of these failures, with a throughput cost that is significant only at 32 clients. A heuristic isolation risk scanner classifies all 21 objects of a small author-built corpus correctly; the 95\% confidence interval for its recall is 0.74--1.00. Harnesses, corpus, and analysis scripts are publicly released.
\end{abstract}


\section{Introduction}
Enterprises are moving mission-critical applications from single-node relational databases such as Oracle to distributed SQL systems to obtain horizontal scalability and multi-region resilience~\cite{spanner,crdb}. A large and growing body of tooling now applies LLMs to the mechanical part of this move, converting schemas and procedural code to a target dialect~\cite{grynets_token,vellala}. This tooling is valuable, but it optimizes for one objective: syntactic and semantic equivalence of the translated code.

Correct translation is not sufficient. Consider a routine that reads an account balance and writes back an incremented value. Under the lock-based read-committed isolation typical of legacy applications, two concurrent executions on the same row both commit: the second writer waits on the first writer's row lock and then proceeds. Unless the routine locks the row it reads or increments in place, one of the two updates is silently lost~\cite{berenson}. Legacy code either guards against this with pessimistic locking or tolerates it. Under the optimistic, serializable concurrency control that several distributed SQL engines use by default, one transaction may instead be aborted with a serialization failure (SQLSTATE 40001), and the client is expected to retry it~\cite{berenson,fekete}. Legacy code rarely contains retry logic, because under its original database it never needed any.

Vendors document that serializable engines surface such conflicts as retryable errors~\cite{crdb}. What is not established is how severe the resulting failures are on unmodified application code, or how effectively lightweight tooling can contain them during migration. A perfectly translated application therefore passes functional tests, which run without contention, and then fails under concurrent production load. Migration teams discover this late and have no systematic way to estimate, before cutover, how much application rework it implies.

This paper argues that AI-assisted migration to distributed SQL must treat \emph{behavioral} risk, not only syntax, as a first-class concern. The way to do so is to wrap probabilistic LLM translation in deterministic verification. Our contributions are:
\begin{itemize}
\item \textbf{A taxonomy and eight architecture patterns} (Section~\ref{sec:design}) that make isolation-dependent risk explicit, wrap high-risk transactions in bounded retry logic, verify behavior before cutover, and govern the go-live decision with measurable objectives.
\item \textbf{A reference architecture and a migration SLI/SLO framework} (Section~\ref{sec:design}) that integrate the patterns into a repeatable pipeline.
\item \textbf{An empirical measurement with significance testing} (Sections~\ref{sec:setup}--\ref{sec:results}) of how transaction abort and retry rates for an identical workload vary across concurrency-control configurations and contention levels, isolating the behavioral effect that the taxonomy targets.
\item \textbf{An implemented isolation risk scanner and an under-load evaluation} of the pipeline against unmodified migration. The evaluation checks the scanner on a small labeled corpus and quantifies the reduction in application-visible failures and its cost.
\end{itemize}

\section{Related Work}

\textbf{Isolation levels and anomalies.} Berenson et al. showed that the ANSI SQL isolation levels are defined ambiguously and characterized the anomalies each permits~\cite{berenson}. Adya gave an implementation-independent theory of weak isolation~\cite{adya}. Fekete et al. showed how snapshot isolation can be made serializable and analyzed the cost~\cite{fekete}. These works explain \emph{why} moving to stronger isolation changes application behavior; they do not provide migration tooling.

\textbf{Concurrency control in distributed SQL.} Spanner introduced globally distributed, externally consistent transactions using synchronized clocks~\cite{spanner}. CockroachDB provides serializable isolation by default with optimistic conflict resolution and has since added a read-committed mode~\cite{crdb}. TiDB supports optimistic and pessimistic modes over Raft-replicated storage~\cite{tidb}. Engines thus differ in default isolation and in whether conflicts cause waiting or aborting. Our evaluation reports the exact version and default for each configuration.

\textbf{Isolation problems in applications.} Warszawski and Bailis showed that database-backed applications running under weaker isolation than they assume are vulnerable to exploitable anomalies~\cite{acidrain}. Elle infers isolation anomalies from observed histories~\cite{elle}. These works study applications under \emph{weaker-than-assumed} isolation. We study the reverse migration path, where the dominant failure is an abort the application cannot handle.

\textbf{Transactional robustness.} A closely related line of work asks, formally, whether a workload can run under a weaker isolation level while still guaranteeing serializable behavior. Vandevoort et al. formalize \emph{transaction templates}, which are typed, parameterized transaction programs derived from stored procedures~\cite{vandevoort21,vandevoort22}. They give tractable algorithms to decide robustness against Read Committed, together with a technique that promotes selected reads to writes to make a non-robust workload robust. Earlier work established the idea of safely using a lower isolation level~\cite{alomari}. That work targets a decision problem (is a given workload provably robust?) using dependency-graph characterizations. It reports abort rate against contention for robust versus non-robust subsets of standard benchmarks.

Our work differs in aim and method. Rather than deciding robustness formally, we \emph{measure} the severity of the resulting aborts on identical application code across concurrency-control models and engines. We also provide lightweight, practitioner-facing tooling for migrating legacy code to distributed SQL: a pattern-based static scanner and a retry-safe execution envelope. Our scanner flags isolation-dependent patterns heuristically rather than proving (non-)robustness. We additionally measure how much a retry-safe pipeline reduces application-visible failures, which the robustness line does not address.

\begin{table}[t]
\caption{Scope of Related Approaches (as Stated in the Cited Works) and of This Work}
\label{tab:related}
\centering
\footnotesize
\setlength{\tabcolsep}{3pt}
\begin{tabular}{@{}lccccl@{}}
\toprule
Approach & Transl. & Detect & Contain & Measure & Basis \\
\midrule
LLM migration~\cite{grynets_token,vellala,grynets_hybrid} & \cmark & -- & -- & -- & tests \\
Robustness~\cite{vandevoort21,vandevoort22} & -- & \cmark & -- & partial & proof \\
ACIDRain~\cite{acidrain} & -- & \cmark & -- & -- & log analysis \\
Elle~\cite{elle} & -- & post hoc & -- & -- & histories \\
This work & \cmark & \cmark & \cmark & \cmark & heuristic \\
\bottomrule
\end{tabular}
\par\smallskip
\parbox{\columnwidth}{\scriptsize Transl.: dialect translation. Detect: identifies isolation-dependent transactions or anomalies. Contain: handles serialization aborts at run time. Measure: quantifies abort severity on application code. Basis: how findings are established.}
\end{table}

\begin{table}[t]
\caption{AI-Assisted Distributed SQL Migration Patterns}
\label{tab:patterns}
\centering
\footnotesize
\begin{tabular}{@{}p{0.30\columnwidth}p{0.29\columnwidth}p{0.29\columnwidth}@{}}
\toprule
Pattern & Problem addressed & Key benefit \\
\midrule
Isolation Risk Scanner & Hidden isolation-dependent code & Pre-migration risk inventory \\
Gated LLM Translation & Unverified generated code & Deterministic checks per object \\
Retry-Safe Transaction Envelope & No handling of 40001 aborts & Bounded, idempotent retries \\
Contention Hotspot Profiler & Unknown conflict hotspots & Targeted redesign \\
Shadow Traffic Comparator & Divergence found late & Side-by-side comparison \\
Cutover Readiness Objectives & Subjective go-live & Measurable criteria \\
Migration Evidence Ledger & Poor traceability & Auditable per-object record \\
Isolation Mode Advisor & Unclear trade-offs & Informed per-workload choice \\
\bottomrule
\end{tabular}
\end{table}

\textbf{LLM-assisted database migration.} Recent work applies LLMs to Oracle-to-PostgreSQL migration. It addresses token cost~\cite{grynets_token} and dependency-aware agent pipelines that pair probabilistic translation with deterministic validation~\cite{grynets_hybrid}. Vendors provide reference implementations that combine agents with automated tests~\cite{vellala}. This line of work targets dialect conversion. To our knowledge, none addresses the behavioral change that arises when the target uses a different concurrency-control model, which is the gap this paper fills.

\textbf{Transactional benchmarking.} OLTP-Bench (BenchBase) provides standard transactional workloads for relational databases~\cite{oltpbench}. Our behavioral study instead uses a focused microbenchmark that isolates the read-modify-write pattern.

\textbf{Positioning.} Table~\ref{tab:related} summarizes the scope of these lines of work as stated by their authors. It is a positioning, not an empirical comparison; a head-to-head evaluation is future work (Section~\ref{sec:threats}).

\section{System Design and Patterns}\label{sec:design}
\begin{figure}[t]
\centering
\includegraphics[width=213bp]{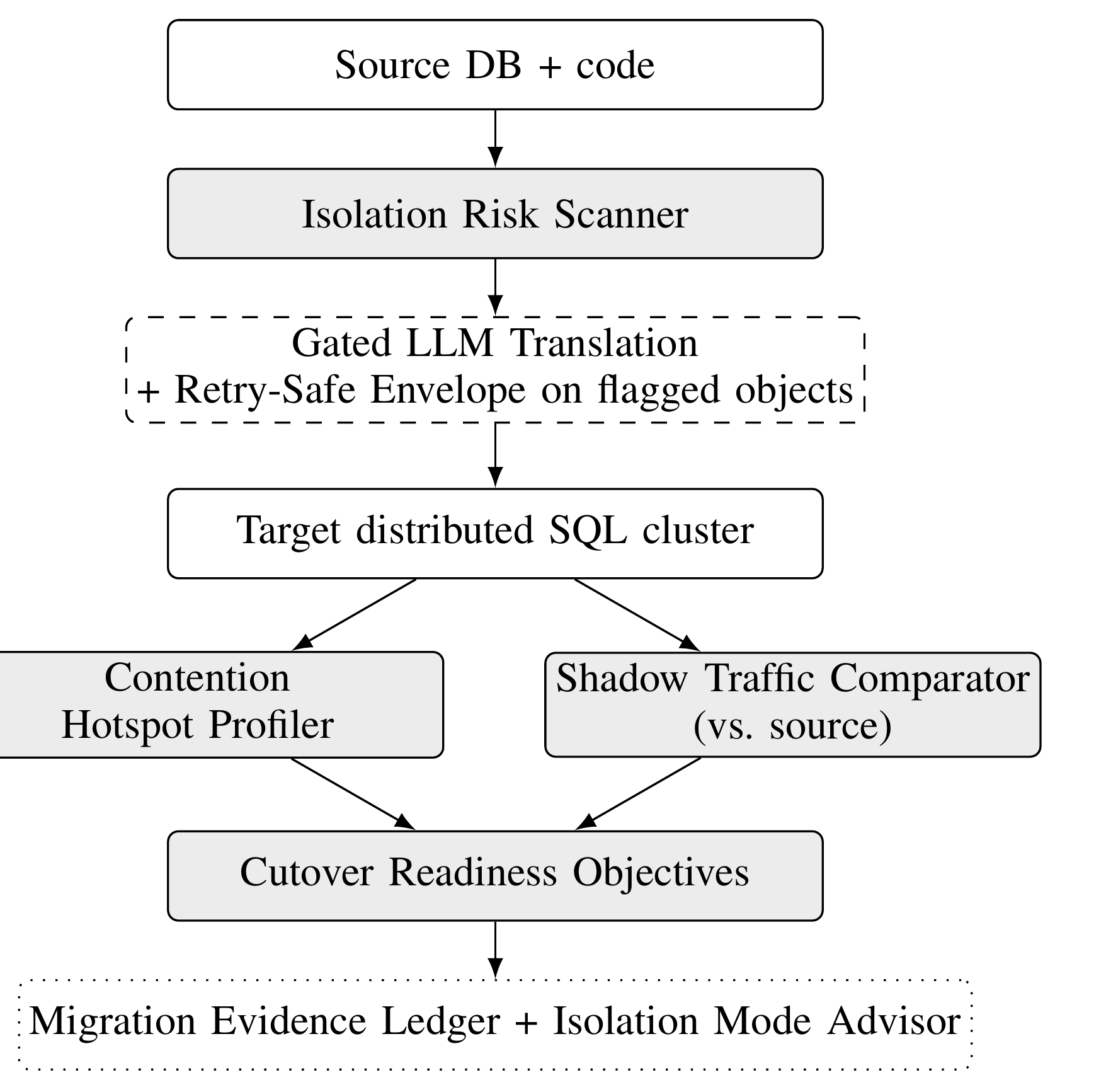}
\caption{Reference architecture for AI-assisted migration to distributed SQL. Probabilistic translation (dashed) is bracketed by deterministic scanning, profiling, shadow comparison, and objective-gated cutover (shaded). The ledger records the outcome of every stage.}
\label{fig:arch}
\end{figure}

We organize the approach as eight patterns, summarized in Table~\ref{tab:patterns} and integrated by the reference architecture of Fig.~\ref{fig:arch}.

\begin{algorithm}[t]
\caption{Retry-Safe Transaction Envelope}\label{alg:envelope}
\begin{algorithmic}[1]
\Require transaction body $T$, maximum attempts $N$, base backoff $b$, cap $b_{\max}$
\State $a \gets 0$
\While{$a < N$}
  \State \textbf{begin} transaction; execute $T$
  \If{commit succeeds}
    \State \Return \textsc{Committed}, $a$ \Comment{$a$ = retries used}
  \ElsIf{error code $\in \{\texttt{40001}, \texttt{40P01}\}$}
    \State \textbf{rollback}; $a \gets a + 1$
    \State sleep $\min(b \cdot 2^{a}, b_{\max})$ \Comment{add jitter in production}
  \Else
    \State \textbf{rollback}; \Return \textsc{Failed}, error
  \EndIf
\EndWhile
\State \Return \textsc{Exhausted}, $a$
\end{algorithmic}
\end{algorithm}

\subsection{Isolation Risk Scanner}
Inspired by, but deliberately lighter-weight than, formal robustness analysis~\cite{vandevoort21}, a static analyzer flags transaction code whose behavior depends on isolation. The taxonomy has eight classes:
\begin{itemize}
\item read-modify-write on hot rows;
\item explicit pessimistic locking;
\item long-running transactions;
\item gap-free numbering;
\item implicit commits and autonomous transactions;
\item check-then-act uniqueness;
\item reliance on statement-level snapshots;
\item exception handlers that swallow errors.
\end{itemize}
The current implementation (Section~\ref{sec:impl}) covers the first four classes and check-then-act. It adds one further rule for unbounded writes, meaning updates or deletes without a primary-key equality predicate. The remaining three classes require control-flow analysis of procedural code and are future work.

Each flagged object receives a risk score
\begin{equation}
s = w_{\max} \cdot c \cdot \ell, \label{eq:score}
\end{equation}
The terms are defined as follows:
\begin{itemize}
\item $w_{\max}$ is the largest class weight among the object's findings (Table~\ref{tab:scanner}).
\item $c \in \{1, 2\}$ is a contention factor that equals 2 if the object reads a table declared hot.
\item $\ell = 1 + 0.1 \cdot \max(0, m - 2)$ is a length factor for an object with $m$ statements.
\end{itemize}
Class weights are set by expert judgment of how likely each class is to abort under optimistic serializable control. The score only ranks findings for review. An object is flagged if any rule fires, so the detection results in Section~\ref{sec:results} do not depend on the weights.

\subsection{Gated LLM Translation}
The LLM proposes a translation for each object, but acceptance is gated by deterministic checks:
\begin{itemize}
\item compilation on the target;
\item behavior-preserving unit tests generated from the source;
\item a check that no flagged isolation pattern was silently removed.
\end{itemize}
This mirrors the probabilistic-proposal / deterministic-validation separation found effective in recent migration pipelines~\cite{grynets_hybrid}.

\subsection{Retry-Safe Transaction Envelope}
High-risk transactions are wrapped in a client-side envelope. It retries serialization failures (40001) and deadlock aborts (40P01) with bounded exponential backoff, as given in Algorithm~\ref{alg:envelope}. Production deployments should randomize the backoff (jitter) so that conflicting clients do not retry in lockstep. The evaluated harness uses deterministic backoff with $b = 1$\,ms and $b_{\max} = 200$\,ms. Because a retried transaction re-executes, the envelope requires idempotency, adding an idempotency key where the source logic is not naturally idempotent.

\subsection{Remaining Patterns}
\begin{itemize}
\item The \emph{Contention Hotspot Profiler} aggregates conflicts per table, index range, and statement during load testing, so redesign effort is focused.
\item The \emph{Shadow Traffic Comparator} sends a sample of reads (and, where safe, replayed writes) to both systems and logs result divergence before cutover.
\item \emph{Cutover Readiness Objectives} (Table~\ref{tab:slo}) block go-live until each objective holds for a sustained period.
\item The \emph{Migration Evidence Ledger} records each object's source, translation, gate results, and approvals in an append-only log for audit.
\item The \emph{Isolation Mode Advisor} reports, per workload, which anomalies become possible if a read-committed target mode is chosen to reduce retries. The trade-off is thereby made explicit rather than left as a default.
\end{itemize}

\begin{table}[t]
\caption{Migration SLI/SLO Framework}
\label{tab:slo}
\centering
\footnotesize
\begin{tabular}{@{}p{0.33\columnwidth}p{0.17\columnwidth}p{0.40\columnwidth}@{}}
\toprule
SLI & SLO & Action if violated \\
\midrule
Objects passing all gates & 100\% & Block cutover \\
Shadow result mismatch rate & $\le 0.01$\% & Investigate; block cutover \\
Transaction retry rate (p95 load) & $\le 1$\% & Redesign hotspot; add envelope \\
Retry-exhausted failures & 0 & Block cutover \\
p95 latency vs.\ source & $\le 1.2\times$ & Tune schema and locality \\
\bottomrule
\end{tabular}
\end{table}

\begin{table}[t]
\caption{Configurations Under Test}
\label{tab:configs}
\centering
\footnotesize
\begin{tabular}{@{}llll@{}}
\toprule
ID & Engine & Version & Isolation \\
\midrule
C1 & CockroachDB & v26.3.21 & serializable (default) \\
C2 & PostgreSQL & 16.15 & read committed \\
C3 & PostgreSQL & 16.15 & serializable \\
\bottomrule
\end{tabular}
\end{table}

\section{Implementation}\label{sec:impl}
The scanner is implemented over the \texttt{sqlglot} SQL parser~\cite{sqlglot}, using the PostgreSQL dialect. Its input is a transaction given as an ordered list of SQL statements, together with a declared list of hot tables and each table's primary key. It does not parse procedural control flow. Structural rules over each statement's abstract syntax tree detect the following:
\begin{itemize}
\item \emph{Read-modify-write}: a non-locking, non-aggregate \texttt{SELECT} on a table followed by an \texttt{UPDATE} of the same table.
\item \emph{Gap-free numbering}: a \texttt{SELECT} containing \texttt{MAX} followed by an \texttt{INSERT}.
\item \emph{Pessimistic locking}: any \texttt{SELECT ... FOR UPDATE}.
\item \emph{Check-then-act}: a \texttt{SELECT} containing \texttt{COUNT} or \texttt{EXISTS} followed by an \texttt{INSERT}.
\item \emph{Unbounded write}: an \texttt{UPDATE} or \texttt{DELETE} whose \texttt{WHERE} clause has no equality on the primary key, or on a column named \texttt{id} or ending in \texttt{\_id}.
\item \emph{Long transaction}: six or more statements.
\end{itemize}
The rules operate at table granularity. They do not check whether the read and the write touch the same row, or whether the value read flows into the write. The scanner emits one record per object with its findings and the score~\eqref{eq:score}.

The gated translation stage is specified at the design level: any LLM may propose translations, and acceptance requires compilation on the target and passing generated tests. We have not implemented or evaluated this stage. The evaluation in Section~\ref{sec:results} uses transactions written by hand in the PostgreSQL dialect, and it targets the behavioral core (scanner and retry envelope), which is independent of how translation is performed.

The retry envelope is a thin client-side wrapper implementing Algorithm~\ref{alg:envelope}. Two self-contained Python harnesses drive the workloads of Section~\ref{sec:setup} against any PostgreSQL-wire-compatible engine. They append per-run, per-cell outcomes to CSV files, and analysis scripts compute the statistics and figures. All of these are released (Section~\ref{sec:artifacts}).

\section{Experimental Setup}\label{sec:setup}

\subsection{Research Questions}
\begin{itemize}
\item \emph{RQ1:} How do abort and retry rates for an identical read-modify-write workload differ across concurrency-control configurations as contention rises?
\item \emph{RQ2:} How much does the retry-safe envelope reduce application-visible failures, and at what latency and throughput cost?
\item \emph{RQ3:} Do the pipeline's isolation-risk scanning and retry-safe execution reduce application-visible failures relative to shipping translated code unmodified?
\end{itemize}

\subsection{Configurations}
We use three concurrency-control configurations:
\begin{itemize}
\item (C1) a distributed SQL engine under its default serializable isolation;
\item (C2) a single-node engine under read-committed isolation;
\item (C3) the same single-node engine under serializable isolation.
\end{itemize}
Table~\ref{tab:configs} records exact versions and defaults.

\subsection{Workloads}\label{sec:workloads}
\textbf{RQ1/RQ2 microbenchmark.} Each transaction reads a row's balance and writes back an incremented value computed by the client: a \texttt{SELECT} followed by \texttt{UPDATE ... SET balance = v}, with no explicit locking. Two parameters control contention:
\begin{itemize}
\item client concurrency $c \in \{1, 2, 4, 8, 16, 32\}$;
\item the number of rows $k \in \{1, 10, 100\}$.
\end{itemize}
Client $i$ always updates row $i \bmod k$. Thus $k = 1$ is maximal contention, and for $k \ge c$ each client owns a private row. Each cell runs for 20\,s with no warm-up, after the table is recreated. The workload contains no randomness.

\textbf{RQ3 mixed workload.} Each client repeatedly draws one of five transaction types, with weights 3:1:1:2:3:
\begin{itemize}
\item read-modify-write on an account row;
\item gap-free numbering (\texttt{SELECT COALESCE(MAX(num),0)+1} followed by an \texttt{INSERT} into a single invoices table);
\item check-then-act (\texttt{COUNT} followed by a conditional \texttt{INSERT});
\item a blind primary-key update;
\item a point read.
\end{itemize}
The target row is drawn uniformly from $k = 4$ account rows. The first three types are the isolation-risky patterns of the corpus in Section~\ref{sec:scanacc}. Each client's random generator is seeded with the client index, so the sequence of transaction types and keys is identical across runs and modes; thread interleaving is not controlled. Concurrency is $c \in \{8, 16, 32\}$, each cell runs for 20\,s, and tables are recreated before each cell.

\subsection{Hardware and Deployment}
All runs use one machine: an Intel Core i5-1035G1 (4 cores, 1.00\,GHz base) with 12\,GB RAM, running 64-bit Windows and Docker Desktop 4.92 (Linux engine, Docker 29.8). CockroachDB runs as a single-node instance and PostgreSQL in a separate container on the same host. The load generator connects over localhost. C1 therefore exercises CockroachDB's concurrency control, but not replication or network latency between nodes. Running every configuration on the same machine keeps the comparison fair.

\begin{figure}[t]
\centering
\includegraphics[width=241bp]{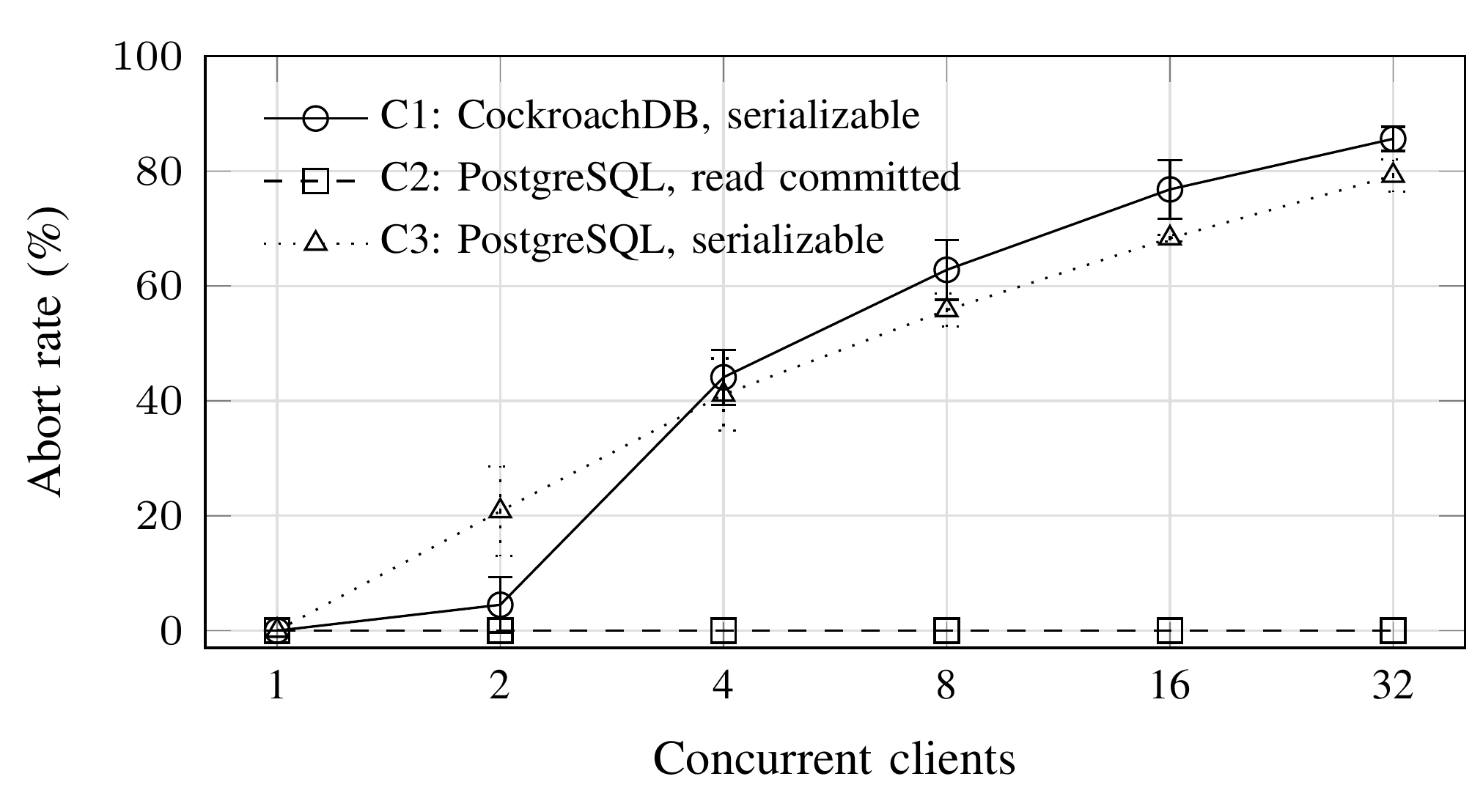}
\caption{Abort rate vs. concurrency at maximum contention ($k = 1$). Read committed (C2) remains at zero aborts; both serializable configurations rise with concurrency. Error bars are Student-$t$ 95\% confidence intervals over 5 (C1) and 4 (C3) runs.}
\label{fig:abort}
\end{figure}

\subsection{Metrics and Statistical Analysis}
For each cell we record:
\begin{itemize}
\item commits, retries, and retry-exhausted failures;
\item abort rate, defined as retries\,/\,(commits\,+\,retries), i.e., the fraction of transaction attempts that aborted;
\item throughput, in commits per second;
\item p50 and p95 latency, measured from a transaction's first attempt to its commit and including retries and backoff.
\end{itemize}
Each RQ1 cell is run five times for C1 and C2 and four times for C3. Each RQ3 cell is run five times per mode.

We report means with Student-$t$ 95\% confidence intervals ($n - 1$ degrees of freedom). The submitted version used a normal approximation, which understated interval widths by 29--38\% for $n = 4$--5. Differences are tested with two-sided Welch $t$-tests~\cite{welch}, with Holm correction~\cite{holm} within each family of five concurrency levels. Where one configuration is identically zero, the test reduces to a one-sample $t$-test of the other configuration against zero. We complement the $t$-tests with exact Mann--Whitney tests~\cite{mannwhitney}. All tests in this paper were computed from per-cell means and standard errors, so they are approximate to the reported rounding. Detection metrics on the corpus are reported with exact Clopper--Pearson intervals~\cite{clopper}.

\subsection{Baselines for RQ3}\label{sec:baselines}
Two modes run on C1.

\emph{Unmodified} (naive) executes every transaction once with no retry handling. Any database error, including a serialization failure, is therefore application-visible, as it is for legacy code that never needed a retry loop. This is the behavior of any migration approach that changes syntax but not error handling, whether manual or LLM-based. It is not intended as a competing tool. It measures the exposure that the pipeline must remove.

\emph{Pipeline} wraps the three transaction types that the scanner flags in the envelope, with at most 20 attempts; the two safe types run unwrapped. The risky flags are set from the scanner's verdicts on the same SQL.

Because the reduction in visible failures comes from retry handling, the comparison quantifies how much exposure targeted retries remove and at what cost. It does not show that targeted wrapping outperforms other retry strategies (Section~\ref{sec:threats}).

\subsection{Reproducibility and Artifacts}\label{sec:artifacts}
The following are released under the MIT license at \url{https://github.com/sharath568/isolation-drift-distributed-sql}:
\begin{itemize}
\item the harnesses (\texttt{isolation\_bench.py} for RQ1/RQ2 and \texttt{migration\_bench.py} for RQ3);
\item the scanner and corpus (\texttt{scanner.py}, \texttt{corpus.json});
\item the analysis scripts;
\item the per-run CSV outputs
\end{itemize}
The repository README lists the commands that regenerate each table and figure. All parameters stated above are the harness defaults used for the reported runs.

\section{Results and Discussion}\label{sec:results}

\subsection{RQ1: The Isolation Model Drives Aborts}
Fig.~\ref{fig:abort} plots abort rate against concurrency for C1--C3 at maximum contention ($k = 1$), and Table~\ref{tab:rq1} reports the values.

The read-committed configuration (C2) aborts no transactions at any concurrency, because conflicting writers wait on row locks rather than aborting. Both serializable configurations (C1, C3) abort a rising fraction of attempts, reaching 85.6\% (C1) and 79.2\% (C3) at 32 clients.

C2's zero abort rate does not, however, mean that C2 executes this code correctly. The transaction writes back a client-computed value without locking the row it read. Two C2 transactions that read the same balance therefore both commit, and one increment is lost~\cite{berenson}. The harness does not audit final balances, so we cannot report how many updates C2 lost. What the comparison isolates is that the same code, which commits silently under read committed, aborts under serializable isolation.

\begin{figure}[t]
\centering
\includegraphics[width=241bp]{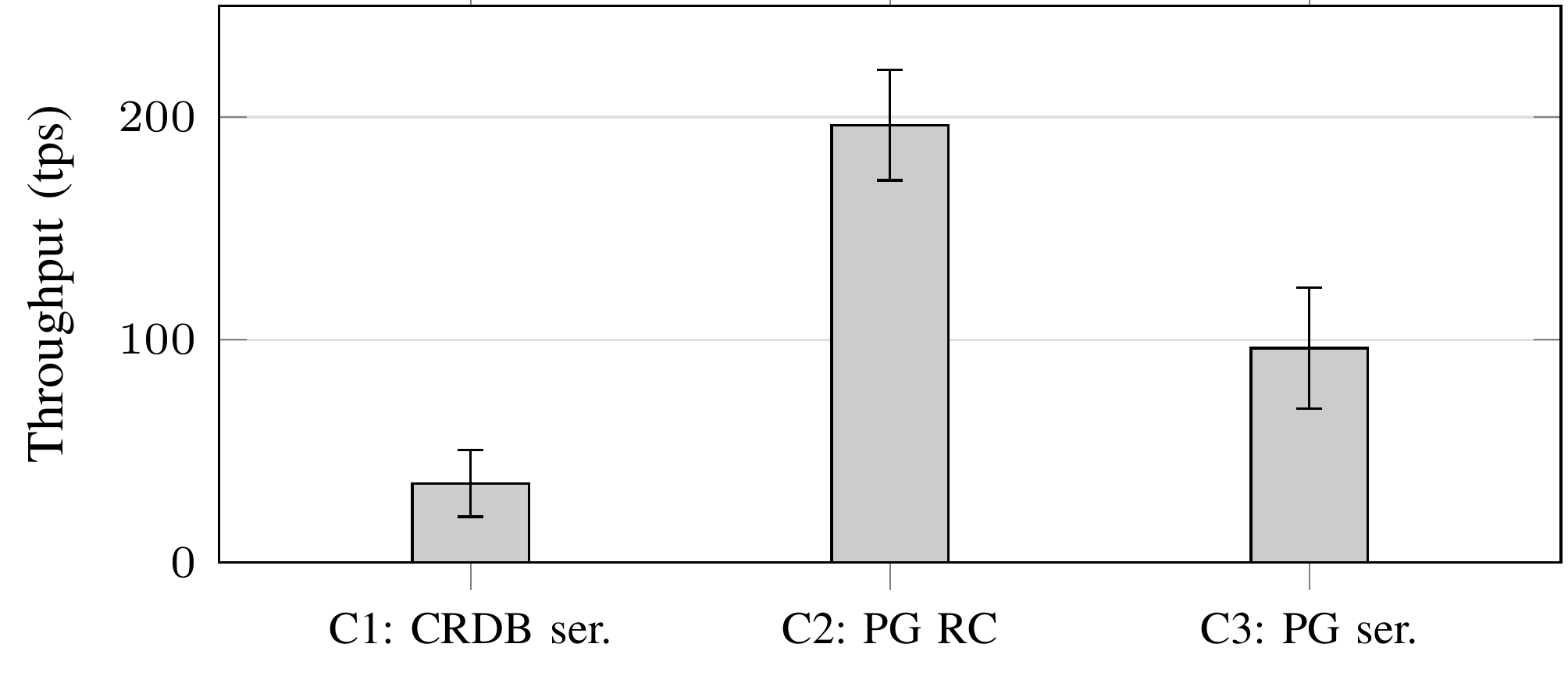}
\caption{Throughput at 32 clients and maximum contention ($k = 1$), from Table~\ref{tab:rq1}. Read committed (C2) sustains the highest throughput while serializing on locks, but for this code it does not prevent lost updates. The serializable configurations pay for aborts and retries, with C1 lowest; all pairwise differences are significant (Table~\ref{tab:welch}). Error bars are Student-$t$ 95\% confidence intervals over 5 (C1, C2) and 4 (C3) runs.}
\label{fig:tput}
\end{figure}

Fig.~\ref{fig:tput} shows the throughput consequence. C2 sustains the highest throughput, partly because it does not prevent these lost updates.

\begin{table}[t]
\caption{RQ1---Abort Rate (\%) by Concurrency at $k = 1$, with Throughput and p95 Latency at 32 Clients (Mean $\pm$ Student-$t$ 95\% CI)}
\label{tab:rq1}
\centering
\footnotesize
\setlength{\tabcolsep}{4pt}
\begin{tabular}{@{}lccc@{}}
\toprule
Concurrency & C1 (CRDB ser.) & C2 (PG RC) & C3 (PG ser.) \\
\midrule
1 & 0.0$\pm$0.0 & 0.0$\pm$0.0 & 0.0$\pm$0.0 \\
2 & 4.5$\pm$4.8 & 0.0$\pm$0.0 & 20.8$\pm$7.8 \\
4 & 44.1$\pm$4.8 & 0.0$\pm$0.0 & 41.1$\pm$6.3 \\
8 & 62.8$\pm$5.2 & 0.0$\pm$0.0 & 55.8$\pm$2.9 \\
16 & 76.8$\pm$5.1 & 0.0$\pm$0.0 & 68.3$\pm$0.6 \\
32 & 85.6$\pm$2.1 & 0.0$\pm$0.0 & 79.2$\pm$2.8 \\
\midrule
Throughput (tps) @32 & 35.5$\pm$15.0 & 196.4$\pm$24.8 & 96.2$\pm$27.1 \\
p95 latency (ms) @32 & 4211$\pm$2101 & 590$\pm$78 & 1871$\pm$349 \\
\midrule
Runs per cell & 5 & 5 & 4 \\
\bottomrule
\end{tabular}
\end{table}

\subsection{Statistical Significance}
Table~\ref{tab:welch} tests the differences in Table~\ref{tab:rq1}.

\emph{Serializable vs. read committed.} Both serializable configurations abort significantly more than C2 from four clients upward (Holm-adjusted $p < 0.001$). C3 also does so at two clients ($p = 0.004$), whereas C1's 4.5\% at two clients is not distinguishable from zero ($p = 0.06$). In these cells every C3 run (from two clients) and every C1 run (from four clients) records aborts, while no C2 run does. The exact Mann--Whitney test, which needs no normality assumption, therefore gives the smallest $p$-values attainable at these sample sizes: 0.016 for C3 and 0.008 for C1.

\emph{Between the serializable engines.} The two engines are close but not equal. C1 aborts significantly more than C3 at 8, 16, and 32 clients, by 6.4--8.5 percentage points. C3 aborts more than C1 at two clients, by 16.3 points. At four clients they are indistinguishable ($p = 0.30$).

\emph{Interpretation.} The serializable isolation model accounts for the bulk of the effect: a gap of 41--86 percentage points to read committed from four clients upward. Engine implementation contributes a smaller, concurrency-dependent difference. Because C1 ran as a single node, this comparison separates concurrency-control models, not distribution. At 32 clients, the throughput ordering C2\,$>$\,C3\,$>$\,C1 and the p95 ordering C1\,$>$\,C3\,$>$\,C2 are significant (all pairwise $p \le 0.04$).

\begin{table}[t]
\caption{RQ1---Two-Sided Welch Tests at $k = 1$ (Holm-Adjusted $p$ per Column; $\Delta = \mathrm{C1} - \mathrm{C3}$ in Percentage Points)}
\label{tab:welch}
\centering
\footnotesize
\begin{tabular}{@{}rrccc@{}}
\toprule
Conc. & $\Delta$ & $p$ C1 vs C3 & $p$ C1 vs C2 & $p$ C3 vs C2 \\
\midrule
2 & $-16.3$ & 0.008 & 0.060 & 0.004 \\
4 & $+3.0$ & 0.30 & $<0.001$ & $<0.001$ \\
8 & $+7.0$ & 0.035 & $<0.001$ & $<0.001$ \\
16 & $+8.5$ & 0.029 & $<0.001$ & $<0.001$ \\
32 & $+6.4$ & 0.005 & $<0.001$ & $<0.001$ \\
\bottomrule
\end{tabular}
\par\smallskip
\parbox{\columnwidth}{\scriptsize At 32 clients (unadjusted): throughput C2$>$C1 and C2$>$C3, $p < 0.001$; C3$>$C1, $p = 0.002$. p95 latency C1$>$C3, $p = 0.04$; C1$>$C2, $p = 0.009$; C3$>$C2, $p = 0.001$. Values computed from per-cell means and standard errors; approximate to reported rounding.}
\end{table}

\subsection{Effect of Contention}
Repeating RQ1 at $k \in \{10, 100\}$ shows that aborts follow row sharing, not concurrency as such. Because client $i$ updates row $i \bmod k$ (Section~\ref{sec:workloads}), the degree of sharing is fixed by $c$ and $k$:
\begin{itemize}
\item $k = 10$. With eight or fewer clients, each client owns a private row, and C1 records no aborts. At 16 clients, six of the ten rows are shared by two clients, and C1 aborts 18.6\% of attempts. At 32 clients, every row is shared by three or four clients, and C1 aborts 42.9\%.
\item $k = 100$. No row is shared at any tested concurrency, so this setting acts as a no-conflict control. C1 records essentially no aborts. C3 still records sporadic aborts. This is consistent with false-positive conflicts from the coarse-granularity predicate locking that PostgreSQL's serializable snapshot isolation may use~\cite{ports}, although we did not confirm the cause.
\end{itemize}
C2 remains at zero aborts throughout. This sweep is the quantitative basis for the Contention Hotspot Profiler pattern: the retries come from a small number of shared hot rows, not from the workload as a whole.

\subsection{RQ2: The Envelope Converts Aborts into Successful Retries}
The RQ1 harness implements Algorithm~\ref{alg:envelope} with up to 50 retries per transaction, $b = 1$\,ms, and $b_{\max} = 200$\,ms. A transaction is recorded as retry-exhausted after its 51st consecutive abort; that client then stops issuing transactions for the remainder of the cell.

Across the $k = 1$ sweep (all concurrency levels, all runs), only 3 C1 transactions and 1 C3 transaction exhausted the budget. In the 32-client C1 cell, the envelope absorbed 20,828 serialization conflicts summed over the five runs, or about 4,170 per run (Table~\ref{tab:rq2}). This corresponds to 5.9 retries per committed transaction, with a 95\% CI of 5.1--7.1 derived from the abort-rate interval.

The budget must be sized accordingly. If attempts aborted independently with probability 0.856, a budget of 10 attempts would be exhausted by 21\% of transactions and a budget of 50 by 0.04\%. This calculation is illustrative only, since attempts are not strictly independent.

The envelope thus converted essentially all aborts into eventually-successful commits. The cost is throughput (35.5 vs. 196.4\,tps for C2, a 5.5-fold reduction) and tail latency (p95 4.2\,s vs. 0.59\,s), both significant (Table~\ref{tab:welch}). This quantifies the price of retaining serializable isolation without application redesign.

\begin{table}[t]
\caption{RQ2---Retry-Safe Envelope at 32 Clients, $k = 1$ (Five Runs; Mean $\pm$ Student-$t$ 95\% CI)}
\label{tab:rq2}
\centering
\footnotesize
\begin{tabular}{@{}p{0.42\columnwidth}cc@{}}
\toprule
Metric & C1 + envelope & C2 (reference) \\
\midrule
Serialization conflicts absorbed (sum of runs) & 20,828 & 0 \\
Retries per committed transaction & 5.9 [5.1, 7.1] & 0 \\
Retry-exhausted transactions ($k = 1$ sweep) & 3 & 0 \\
Throughput (tps) & 35.5$\pm$15.0 & 196.4$\pm$24.8 \\
p95 latency (ms) & 4211$\pm$2101 & 590$\pm$78 \\
Retry budget / backoff & 50 retries / 1--200\,ms & n/a \\
\bottomrule
\end{tabular}
\end{table}

\subsection{RQ3: Scanner Accuracy}\label{sec:scanacc}
We built a labeled corpus of 21 transactions: 12 isolation-risky and 9 safe. They contain 13 labeled pattern instances, because one object combines read-modify-write with a long transaction. The author wrote the corpus to exemplify the taxonomy, and each object consists of one to eight PostgreSQL statements.

Against object-level ground truth, the scanner classifies all 21 objects correctly (TP\,=\,12, TN\,=\,9) and recovers all 13 pattern instances (Table~\ref{tab:scanner}). With only 12 risky and 9 safe objects, however, the exact 95\% intervals are wide:
\begin{itemize}
\item precision and recall: 0.74--1.00;
\item specificity: 0.66--1.00;
\item accuracy: 0.84--1.00.
\end{itemize}
A zero-error result on 21 objects is compatible with a true error rate of up to 13\% (exact one-sided 95\% bound). The corpus and the rules come from the same author and the same taxonomy. This result is therefore a check that the rules implement the taxonomy as intended, not an estimate of accuracy on independent code.

Inspection of the rules shows where they would miss risk, or over-flag, on such code:
\begin{itemize}
\item An aggregate read followed by an \texttt{UPDATE} matches no rule. This is the write-skew pattern that serializable engines resolve by aborting~\cite{fekete}. The read-modify-write rule excludes aggregate reads, and the check-then-act rule requires an \texttt{INSERT}.
\item Read-modify-write is matched at table rather than row granularity, which can over-flag unrelated reads and writes of the same table.
\item The unbounded-write rule accepts any equality on a column named \texttt{id} or ending in \texttt{\_id} as a key predicate.
\item Procedural control flow is not analyzed.
\end{itemize}
Section~\ref{sec:threats} describes an independent evaluation.

\begin{table}[t]
\caption{RQ3---Isolation Risk Scanner on the 21-Object Author-Built Corpus (Exact 95\% Clopper--Pearson Intervals)}
\label{tab:scanner}
\centering
\footnotesize
\begin{tabular}{@{}lcc@{}}
\toprule
Pattern class & Recall (found/labeled) & Class weight \\
\midrule
Read-modify-write & 4/4 & 5 \\
Gap-free numbering & 2/2 & 5 \\
Pessimistic locking & 2/2 & 3 \\
Check-then-act & 2/2 & 4 \\
Unbounded write & 2/2 & 4 \\
Long transaction & 1/1 & 2 \\
\midrule
\multicolumn{3}{@{}l@{}}{Object level: TP\,=\,12, TN\,=\,9, FP\,=\,FN\,=\,0} \\
\multicolumn{3}{@{}l@{}}{Precision 1.00 [0.74, 1.00]; recall 1.00 [0.74, 1.00]} \\
\multicolumn{3}{@{}l@{}}{Specificity 1.00 [0.66, 1.00]; accuracy 1.00 [0.84, 1.00]} \\
\bottomrule
\end{tabular}
\end{table}

\begin{table}[t]
\caption{RQ3---Application-Visible Failure Rate (\%) and Throughput (tps) on C1: Unmodified vs. Pipeline (Five Runs; Mean $\pm$ Student-$t$ 95\% CI; $p$: Welch Test on Throughput)}
\label{tab:rq3}
\centering
\footnotesize
\setlength{\tabcolsep}{3pt}
\begin{tabular}{@{}rccccc@{}}
\toprule
 & \multicolumn{2}{c}{Failure rate (\%)} & \multicolumn{2}{c}{Throughput (tps)} & \\
\cmidrule(lr){2-3}\cmidrule(lr){4-5}
Conc. & Unmod. & Pipeline & Unmod. & Pipeline & $p$ \\
\midrule
8 & 11.3$\pm$0.5 & 0.0$\pm$0.0 & 185$\pm$52 & 167$\pm$50 & 0.51 \\
16 & 19.9$\pm$0.1 & 0.0$\pm$0.0 & 191$\pm$43 & 138$\pm$54 & 0.07 \\
32 & 28.4$\pm$0.3 & 1.0$\pm$0.5 & 207$\pm$46 & 116$\pm$45 & 0.004 \\
\bottomrule
\end{tabular}
\end{table}

\subsection{RQ3: Under-Load Comparison}
We run the mixed workload of Section~\ref{sec:workloads} against C1 in the two modes of Section~\ref{sec:baselines}. Table~\ref{tab:rq3} reports application-visible failure rate and throughput.

Unmodified code exposes application-visible failures in 11.3\%, 19.9\%, and 28.4\% of transactions at 8, 16, and 32 clients. These rates track the serialization-abort rates of RQ1, because without retry handling every abort surfaces to the application. The pipeline absorbs these aborts as retries. Across all runs it converted 19,223 serialization conflicts into successful commits and reduced application-visible failures from 15,289 to 104, a 99.3\% reduction. The residual failures are confined to the highest concurrency, where a few transactions still exhausted the 20-attempt budget. Every failure-rate difference is significant ($p < 0.001$), and the per-run values of the two modes do not overlap at any level.

The protection costs throughput. The reduction is 10\% at 8 clients and 28\% at 16 clients, neither statistically significant ($p = 0.51$ and 0.07). At 32 clients the reduction is 44\% (207 to 116\,tps, $p = 0.004$). This is the price of retaining serializable correctness without redesigning the hot transactions, which is what the Contention Hotspot Profiler and schema redesign address.

\subsection{Consistency of Reported Counts}
With five 20-s runs per cell, the commits in a cell total $100\times$ the mean throughput. The pooled totals reported above can therefore be cross-checked against the per-run rates in the tables:
\begin{itemize}
\item For C1 at 32 clients, 35.5\,tps and an 85.6\% abort rate imply about 21,100 retries, within 2\% of the 20,828 recorded.
\item For the unmodified mode, the throughputs and failure rates in Table~\ref{tab:rq3} imply about 15,300 failures across the three concurrency levels, within 0.2\% of the 15,289 recorded.
\item For the pipeline at 32 clients, the 104 recorded failures correspond to a pooled rate of 0.9\%, close to the 1.0\% mean of per-run rates.
\end{itemize}
Small gaps are expected, because the tables average per-run rates whereas the totals pool counts.

\subsection{Is the Overhead Acceptable?}
We do not claim it is, and the framework is designed so that it need not be.

\emph{Against the cutover objectives.} We measure against the objectives of Table~\ref{tab:slo}, using C2 as a stand-in for the lock-based source. C1 with the envelope at $k = 1$ and 32 clients violates three objectives:
\begin{itemize}
\item its retry rate is 85.6\%, against an objective of at most 1\%;
\item its p95 latency is $7.1\times$ the reference, against at most $1.2\times$;
\item 3 transactions exhausted their budget, against an objective of zero.
\end{itemize}
The framework therefore blocks cutover and prescribes hotspot redesign. This is the intended outcome: the envelope keeps failures from reaching users while the profiler directs the redesign.

\emph{Dependence on contention.} In RQ3, the throughput reduction is not significant at 8 or 16 clients. At $k = 10$ with no more than eight clients, and at $k = 100$, C1 records no or essentially no aborts and would meet the retry objective.

\emph{Raw throughput overstates the unmodified mode.} At 32 clients, unmodified code commits 207 transactions per second but returns errors for about 82 more, which is 28.4\% of attempts. Whether those requests are lost or resubmitted upstream determines which mode completes more business operations.

Absolute throughputs measured on a 4-core laptop should not be extrapolated to production clusters. The relative costs are the result.

\subsection{Discussion}
The measurements support the paper's central claim, with two qualifications made explicit here.

First, an identical read-modify-write transaction aborts on most attempts under serializable isolation at maximum contention and never under read committed. Under read committed, however, it risks lost updates instead.

Second, the serializable model accounts for most of the difference, but the two serializable engines differ by a smaller, significant margin.

The retry-safe envelope makes serializable isolation survivable without redesign, but at a several-fold throughput and tail-latency cost. It is therefore a safety net rather than a substitute for addressing hot rows, and the cutover objectives encode exactly this by blocking go-live. The contention sweep shows that aborts arise where clients share rows. This is why the Isolation Risk Scanner and Contention Hotspot Profiler target specific objects rather than the whole application.

For migration teams, the practical implication is that functional testing, which runs without contention, cannot reveal this risk. Pre-cutover contention testing plus retry-safe envelopes on flagged transactions should be standard practice when the target uses serializable isolation. Choosing a read-committed target mode to avoid retries should be an explicit decision, informed by the anomalies it admits.

\section{Threats to Validity and Future Work}\label{sec:threats}
\textbf{Construct validity.} Abort rate counts aborted attempts, not failed business operations. The envelope's success is measured by commits, not by the correctness of the final state. The harness does not audit balances, so C2's lost updates are argued from the code, not measured.

\textbf{Internal validity.}
\begin{itemize}
\item Runs are short (20\,s) and have no warm-up.
\item They execute on a 4-core laptop shared by the engines and the load generator, which inflates run-to-run variance (e.g., $\pm$45--52\,tps in Table~\ref{tab:rq3}).
\item A client whose transaction exhausts its retry budget stops for the rest of the cell.
\item Each cell has four or five runs, so tests have limited power, and $p$-values computed from rounded summaries are approximate.
\end{itemize}

\textbf{External validity.}
\begin{itemize}
\item The microbenchmark isolates one pattern at a deliberately extreme contention level. Its abort rates are an upper reference point, not a prediction for enterprise workloads; the mixed workload already shows lower rates (11--28\%).
\item CockroachDB ran as a single node, so network and replication latency were not exercised. These lengthen transactions and conflict windows; we expect them to raise abort rates but have not measured this.
\item Engine behavior changes across versions, so results apply to the versions in Table~\ref{tab:configs}.
\item The scanner corpus is small, synthetic, and author-built. The scanner analyzes SQL statement lists rather than procedural code, and the LLM translation stage is not implemented or evaluated.
\end{itemize}

\textbf{Future work.}
\begin{enumerate}
\renewcommand{\labelenumi}{(\roman{enumi})}
\item Evaluate the scanner on independent, public transaction programs, such as the BenchBase workloads~\cite{oltpbench} (e.g., TPC-C and SmallBank). Reference labels would be obtained from formal robustness analysis~\cite{vandevoort21,vandevoort22}, which also yields a head-to-head comparison with that approach.
\item Add stronger RQ3 baselines: blanket retry of every transaction, driver-level retry, a read-committed target mode, and a \texttt{SELECT ... FOR UPDATE} variant of the read-modify-write transaction.
\item Repeat RQ1--RQ3 on a multi-node cluster and on server-class hardware, with longer runs.
\item Audit final state to quantify lost updates under read committed.
\item Insert envelopes automatically, and learn scanner weights from production traces.
\end{enumerate}

\section{Conclusion}
We presented eight architecture patterns and a reference architecture that make AI-assisted migration to distributed SQL treat behavioral risk, not only syntax, as a first-class concern. We complemented them with an empirical study of how the target concurrency-control model affects post-migration failure.

Under maximum contention, an identical read-modify-write transaction aborted on 85.6\% of attempts on a serializable distributed engine and on 79.2\% on a single-node serializable engine. It never aborted on a read-committed configuration, which instead admits lost updates for this code. The differences between serializable and read-committed isolation are statistically significant from four clients upward, and the two serializable engines differ by a smaller margin. Aborts disappeared when clients no longer shared rows.

A bounded retry envelope absorbed 20,828 conflicts at 32 clients, with three exhausted transactions across the sweep, at a 5.5-fold throughput cost. On a mixed workload, wrapping scanner-flagged transactions cut application-visible failures by 99.3\% relative to unmodified code. The throughput cost was significant only at the highest concurrency. The isolation risk scanner classified a small author-built corpus without error. This validates its rules against the taxonomy, but not its accuracy on independent code.

The approach gives migration teams a systematic way to estimate and contain retry-related risk before cutover, rather than discovering it in production. Independent scanner evaluation, multi-node deployments, and stronger baselines are the next steps.

\section*{Acknowledgment}
Portions of this manuscript were drafted with AI assistance. All technical content, experiments, and results were designed, executed, and verified by the author, who takes full responsibility for the work, consistent with IEEE policy.

\end{document}